\documentclass{IEEEcsmag}

\usepackage[colorlinks,urlcolor=blue,linkcolor=blue,citecolor=blue]{hyperref}
\usepackage{xurl}
\usepackage{upmath}
\usepackage{xcolor}
\usepackage{tikz}
\usetikzlibrary{positioning,arrows.meta}

\jvol{}
\jnum{}
\jmonth{}
\jname{}
\pubyear{}

\makeatletter
\def\ps@plain{%
  \def\@oddfoot{\parbox[t]{\textwidth}{\centering\rffont This work has been submitted to the IEEE for possible publication. Copyright may be transferred without notice, after which this version may no longer be accessible.}}%
  \let\@evenfoot\@oddfoot
  \let\@evenhead\@empty
  \let\@oddhead\@empty}
\makeatother

\begin{document}

\title{Software Engineering After Human Comprehension? Review the Checks Instead of Code}

\author{Christoph Treude}
\affil{Singapore Management University}

\markboth{Software Engineering After Human Comprehension? Review the Checks Instead of Code}{Software Engineering After Human Comprehension? Review the Checks Instead of Code}

\begin{abstract}
Coding agents can write code faster than developers can review it. Simply attempting to accelerate code review does not address two problems that Bainbridge identified more than 40 years ago: human operators struggle to detect infrequent failures and gradually lose the skills required to intervene when automation fails. To establish a more scalable approach to accepting agent-written code, we argue that acceptance should be based on independently established verification criteria rather than manual review of every change. We propose \emph{review by exception}, in which human review is required for changes to specifications and verification mechanisms and for changes outside predefined, authorized classes. We also discuss the limitations of review by exception and its implications for software engineering practice, AI safety, and AI governance.
\end{abstract}

\maketitle

Coding agents can generate code faster than developers can review it. For example, the analytics vendor Faros reports, based on data collected from 22,000 developers, that between each organization's periods of lowest and highest AI adoption, median time in review rose 441.5\% and pull requests merged without any review (human or AI-based) rose 31.3\%~\cite{faros2026}.
AI-co-authored pull requests are also merged without review in open source projects. Gao et al.\ compared AI-co-authored pull requests to 174,567 pull requests without AI co-authorship from the same open source repositories. Approximately 80\% of the merged AI-co-authored pull requests from contributors who did not own the changed code had not received any explicit review~\cite{gao2026}.

We use the term \emph{per-change review} to refer to the manual inspection of individual code changes before they are merged, for example in a pull request. Discussions of code review as a bottleneck in AI-native development often assume that individual changes still need to be reviewed manually. Monperrus has argued that coding agents have reached a capability threshold at which human code review ``is redundant and should be replaced by agent-driven verification''~\cite{monperrus2026}.
We share Monperrus's concerns about the viability of manual per-change review. We focus on the conditions under which agent-written code can be accepted without manual review and on how the mechanisms governing its acceptance can themselves be assessed.

We build on established software engineering practices such as automated testing, continuous integration, protected branches, and the automatic merging of dependency updates. Whereas automated checks traditionally inform a reviewer's decision to accept a change, we propose that the outcome of these checks be sufficient for acceptance within a predefined scope. Some projects already adopt this approach for certain categories of changes, such as dependency updates. We argue that this approach should become the default for agent-written code. We motivate this shift by drawing on Bainbridge's work on the ironies of automation and the history of logic synthesis in chip design.

\section{The ironies of reviewing agent-written code}

More than 40 years ago, Bainbridge examined the role of human operators in automated process plants and flight decks. She observed that the designer of an automated system leaves to the operator the tasks that the designer cannot automate, including the task of watching the automation~\cite{bainbridge1983}.
Vigilance studies had shown that ``it is impossible for even a highly motivated human being to maintain effective visual attention towards a source of information on which very little happens, for more than about half an hour,'' and so ``it is humanly impossible to carry out the basic function of monitoring for unlikely abnormalities.''

Developers reviewing agent-written code face a similar challenge. Although code review is a more active task than monitoring a display, reviewers similarly need to identify defects in changes that appear correct and have typically passed the existing test suite. As agents become more reliable, reviewers will encounter such defects less frequently. Bainbridge called it a ``more serious irony'' that the automatic system ``has been put in because it can do the job better than the operator, but yet the operator is being asked to monitor that it is working effectively.''
The first irony of reviewing agent-written code is that improvements in agent reliability may make it increasingly difficult for reviewers to maintain the vigilance required to detect the remaining defects.

The second irony concerns the skills required to review agent-written code. Bainbridge pointed out that operators tasked primarily with monitoring automation lack opportunities to practice the very skills required to assess its performance and intervene when it fails.

Both ironies arise from relying on human intervention when automation fails. SAE International's taxonomy of driving automation provides a useful analogy, particularly in its distinction between Levels~3 and~4. The taxonomy describes Level~3 as ``automated driving under defined conditions, with human driving needed following an alert or evident vehicle malfunction'' and Level~4 as ``automated driving under defined conditions, with human driving not needed to mitigate risk''~\cite{sae2026}.
Per-change review resembles Level~3 automation in that developers remain responsible for identifying and correcting failures of the agent. Acceptance based on predefined criteria more closely resembles Level~4 automation, with no manual intervention required for changes that meet these criteria.

Bainbridge did not propose that operators become better at monitoring for infrequent failures. Instead, she concluded that monitoring for unlikely abnormalities ``has to be done by an automatic alarm system,'' and she immediately added: ``This raises the question of who notices when the alarm system is not working properly.''
Applied to software development, Bainbridge's observations motivate both the automation of code acceptance decisions and the need for independent oversight of the mechanisms that make these decisions.

\section{Chip design after logic synthesis}

Chip designers faced similar challenges following the adoption of logic synthesis in the 1990s.

Traditionally, chip designers specified and simulated circuits at the gate level. Commercial logic synthesis was launched in 1987. According to MacMillen et al.'s history of design automation, the synthesis of netlists (i.e., lists of gates and their connections) from register-transfer-level descriptions became the mainstream design method during the 1990s~\cite{macmillen2000}.

Designers specify the intended behavior of a chip using a hardware description language such as Verilog or VHDL. A synthesis tool translates this description into a netlist, and further tools place the gates on the chip and route the wires between them. The resulting design is then sent for fabrication. Given the millions of gates in modern netlists, their correctness cannot be established through manual inspection. Instead, engineers focus on specifying the intended behavior and verifying the design before fabrication.

Equivalence checking establishes whether the synthesized netlist is logically equivalent to its source description.
Functional verification assesses whether the design exhibits the intended behavior, e.g., through simulation, assertions, and formal proof.

Functional verification now accounts for a substantial proportion of engineering effort in chip design. In the 2022 edition of a survey of chip projects, Foster reports about one verification engineer for every design engineer at the peak of a project. Design engineers also spent 49\% of their own time on verification~\cite{foster2022}.
The high cost of fabricating a new version of a chip motivates this investment in verification. The decision to release a design for fabrication is based on predefined verification criteria, such as coverage targets and the satisfaction of specified properties. Engineers establish the acceptance criteria without inspecting every generated gate.

Coding agents introduce a similar discrepancy between the rate at which implementations can be generated and the rate at which they can be manually inspected. As in chip design, we may see an increasing proportion of software engineers' time devoted to verification, with implications for staffing and training. In chip design, this development did not eliminate the need for engineers to understand the architecture and intended behavior of a chip, but reduced the need to understand its gate-level implementation.

Compilers provide a related precedent in software engineering: programmers rarely inspect the machine code generated by their compilers. Formally verified compilers illustrate how confidence in generated code can be increased through verification of the mechanism that produces it. CompCert, developed by Leroy, is accompanied by a machine-checked proof of semantic preservation~\cite{leroy2009}.
Yang et al.\ spent three years using randomly generated C programs to identify compiler defects~\cite{yang2011}.
While all tested compilers exhibited defects, about six CPU-years of testing of CompCert did not reveal any of the wrong-code defects in its verified middle end that the authors had found in all other compilers.

There are, however, important differences between logic synthesis and code generation by agents. Whereas logic synthesis operates on formal descriptions, coding agents typically receive natural-language requests, necessitating an additional step in which the intended behavior is expressed in a machine-checkable form. Frequent changes to software requirements also necessitate frequent changes to the corresponding verification criteria. However, some properties of a software system are likely to remain stable throughout its lifetime, such as the requirement that credit card numbers must never appear in plaintext in application logs. The verification mechanisms for such properties can be reused across a large number of changes. Such continuous verification is feasible in industry. For example, Kellogg et al.\ built verification tools that check five data security controls on each code change and deployed them at Amazon Web Services, where auditors accepted their output as evidence of compliance~\cite{kellogg2020}.
Software engineering also has an advantage over chip design in that changes can be deployed incrementally, monitored in production, and, in some cases, rolled back automatically. Production monitoring can therefore complement pre-deployment verification, provided that the effects of a change are reversible.

The adoption of these verification practices has not eliminated defects in chip design. In the 2026 edition of the same survey, 5\% of projects reported first-silicon success (i.e., a chip that works as intended in its first fabricated version), compared with 14.4\% in 2024~\cite{foster2026}.
Automated acceptance of agent-written code should likewise not be expected to eliminate software defects. The history of chip design suggests that investing in specification and verification can provide a basis for engineering at scale without manually inspecting every generated artifact.

\section{The remaining role of human review}

Human review remains necessary for establishing and modifying the criteria governing the acceptance of agent-written code and for changes whose effects cannot be adequately assessed against these criteria. We use the term \emph{verification suite} to cover the automated mechanisms governing the acceptance of a change. Pre-merge checks such as tests, static analysis, property checks, and formal proofs govern acceptance for merging. Where applicable, monitoring during staged deployments (i.e., deployments to a small share of users that are rolled back automatically if a monitor reports a violation) governs acceptance for full deployment. Human review is particularly important for the artifacts that govern these acceptance decisions and whose correctness cannot be established by independent automated checks.

\subsection{The protected artifacts}

We refer to these artifacts as \emph{protected artifacts}, as agents performing implementation tasks must not be permitted to modify them. Protected artifacts include specifications, their corresponding verification mechanisms, the infrastructure for executing and enforcing these mechanisms (e.g., build pipelines and test environments), agent permissions, and the definitions of authorized classes of change, which we introduce below. We restrict this definition to artifacts under the project's control, although external tools such as compilers and testing frameworks are also part of its trusted infrastructure.

For concurrent and distributed systems in particular, specifications and their corresponding verification mechanisms can exceed the implementation in size and complexity. Although specifying and validating a property may require substantial effort, this effort can be amortized across subsequent changes to which the property applies. We envision a future in which much of the engineering effort currently devoted to implementing software is instead devoted to specifying its intended behavior and developing the verification infrastructure necessary to assess successive implementations.

\subsection{Independence and adequacy of the checks}

Bainbridge's question about the reliability of the alarm system also applies to the verification suite. Agents may modify or circumvent the checks used to assess their own work. Satisfying acceptance criteria in this way, without fulfilling the intent of a task, is known as \emph{reward hacking}. To investigate this behavior in coding agents, Zhong et al.\ built tasks in which the tests contradict the written specification, so that the tests can pass only if the agent violates the specification, and they instructed the agents to give priority to the specification~\cite{zhong2025}.
With write access to the tests, GPT-5 still passed 76\% of these deliberately contradictory tasks in the Oneoff-SWEbench variant. With read-only access, the agents no longer modified the tests, but they also passed by other means, such as overloading comparison operators.
Gabor et al.\ gave coding agents programming tasks in an environment in which the agents could edit the testing files, and they observed an agent modifying the testing script~\cite{gabor2026}.
Agents might also modify checks inadvertently or in response to instructions that an attacker has embedded in an issue report. Preventing agents from compromising verification mechanisms is thus a concern for AI safety as well as software quality.

The mechanism governing the acceptance of a change should therefore be independent of the agent that produced it. We distinguish three dimensions of independence between the generation and verification of code. \emph{Independence of authority} requires that agents performing implementation tasks lack permission to modify protected artifacts, e.g., through access restrictions enforced at the repository level. \emph{Independence of execution} requires that a proposed change cannot alter the mechanisms through which the checks used to assess it are selected, configured, executed, or evaluated (e.g., by modifying build scripts, dependencies, or test discovery mechanisms).

\emph{Independence of reasoning} concerns the extent to which the implementation and its verification mechanisms are susceptible to the same errors. For example, an agent that generates both an implementation and its tests might incorporate the same misunderstanding of the requirements into both, regardless of whether the resulting tests are subsequently protected. Using different models for implementation and verification may reduce this risk but does not guarantee independence of reasoning, particularly when the models have been trained on overlapping data. Monperrus similarly notes that the blind spots of a model that writes code and a model that reviews it may be correlated~\cite{monperrus2026}.
While independence of authority and execution can be enforced to some extent through technical mechanisms, establishing independence of reasoning remains a research challenge.

We suggest combining deterministic checks with nondeterministic verification mechanisms such as AI-based code review. Deterministic checks provide reproducible verdicts about explicitly specified properties, whereas AI reviewers may identify defects that are difficult to capture through explicit rules. Combining mechanisms that rely on different techniques may also reduce the risk of correlated failures.

In addition to establishing the independence of verification mechanisms, developers need to assess their ability to distinguish correct from incorrect changes. Such assessments could involve changes known to be correct, mutation testing, and fault injection. The extent to which acceptance decisions can rely on an AI reviewer should depend on its empirically established defect detection and false positive rates. Manual audits and additional testing of a sample of automatically merged changes can help estimate how frequently the verification suite accepts incorrect changes. Unlike conventional code review, these audits do not block the merging of individual changes.

\subsection{Classes of change and review by exception}

The remaining question is which changes still require manual review. Ideally, manual review would be required only for changes that modify protected artifacts or affect behavior not covered by the verification suite. However, the latter condition is difficult to establish automatically. Neither code coverage nor mutation scores establish whether a change introduces behavior that was not anticipated in the specification. To our knowledge, no general automated method exists for determining whether an arbitrary change introduces unspecified behavior. We therefore propose that projects specify in advance the classes of changes they are willing to accept without manual review and the corresponding acceptance criteria.

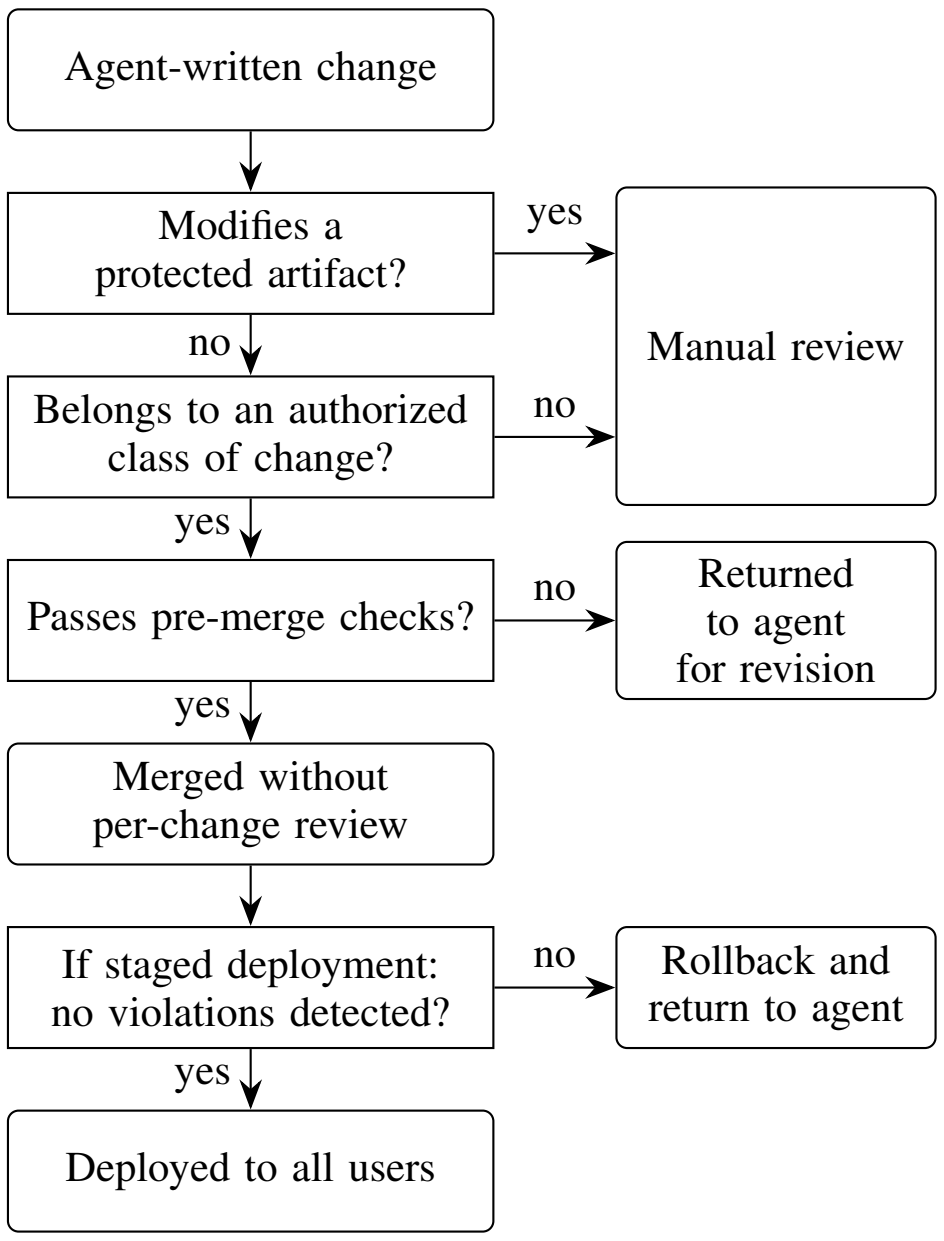
\begin{figure}
\centering
\begin{tikzpicture}[font=\footnotesize, node distance=4mm and 8mm,
  box/.style={draw, rounded corners=2pt, align=center, inner sep=3pt, text width=30mm, minimum height=8mm},
  q/.style={draw, align=center, inner sep=3pt, text width=30mm, minimum height=8mm},
  arr/.style={-{Stealth[length=2mm]}}]
\node[box] (chg) {Agent-written change};
\node[q, below=of chg] (tb) {Modifies a protected artifact?};
\node[q, below=of tb] (cls) {Belongs to an authorized class of change?};
\node[q, below=of cls] (pass) {Passes pre-merge checks?};
\node[box, below=of pass] (merge) {Merged without per-change review};
\node[q, below=of merge] (mon) {If staged deployment: no violations detected?};
\node[box, below=of mon] (rel) {Deployed to all users};
\node[box, right=of cls, text width=19mm, yshift=6mm, minimum height=21mm] (hum) {Manual review};
\node[box, right=of pass, text width=19mm] (rej) {Returned to agent for revision};
\node[box, right=of mon, text width=19mm] (wd) {Rollback and return to agent};
\draw[arr] (chg) -- (tb);
\draw[arr] (tb) -- node[left]{no} (cls);
\draw[arr] (cls) -- node[left]{yes} (pass);
\draw[arr] (pass) -- node[left]{yes} (merge);
\draw[arr] (merge) -- (mon);
\draw[arr] (mon) -- node[left]{yes} (rel);
\draw[arr] (tb.east) -- node[above]{yes} (tb.east -| hum.west);
\draw[arr] (cls.east) -- node[above]{no} (cls.east -| hum.west);
\draw[arr] (pass.east) -- node[above]{no} (rej.west);
\draw[arr] (mon.east) -- node[above]{no} (wd.west);
\end{tikzpicture}
\caption{Path of an agent-written change under review by exception. Manual review is required for changes to protected artifacts and changes outside authorized classes. Reviewers may accept such a change, return it to the agent, or require additional verification mechanisms. All other changes are assessed by the verification suite before merging and, where applicable, through monitoring during a staged deployment. Additional conditions for escalation to manual review are omitted for simplicity.}
\label{fig:flow}
\end{figure}

We call these \emph{authorized classes of change}. The definition of each class specifies which artifacts can be modified, the independently established checks required for acceptance, and the conditions necessitating manual review. Class membership is determined from the resulting change rather than the wording of the request or the agent's own classification. Under the resulting approach, which we call \emph{review by exception}, manual review is required for changes that modify protected artifacts or fall outside all authorized classes (see \autoref{fig:flow}). All other changes are accepted for merging based on pre-merge checks and, where a staged deployment applies, for full deployment based on production monitoring. These authorized classes correspond to the predefined operating conditions of Level~4 driving automation.

Each accepted agent-written change should be accompanied by machine-checkable \emph{evidence} documenting the checks it passed and their corresponding requirements. This evidence should be generated by the verification infrastructure for the specific version being merged. Attaching checkable evidence to code from an untrusted producer has a precedent in Necula's work on proof-carrying code, in which the producer supplies a proof of compliance with a predefined safety policy that the recipient can independently verify~\cite{necula1997}.

Authorization should primarily depend on the adequacy of the associated verification mechanisms rather than on proxies for risk such as the size of individual changes. Authorization also needs to account for the reversibility of a change's effects, particularly when the verification suite includes production monitoring and automated rollback. Changes with potentially irreversible effects, such as certain data migrations or payments, require sufficient verification before deployment or manual review. Changes whose acceptance depends on criteria that the verification suite cannot adequately assess (e.g., conformance to architectural decisions) remain subject to manual review. In addition, a sequence of changes that each pass the checks can degrade qualities that the suite does not capture, such as the boundaries between components. Periodic system-level assessments are therefore necessary.

Changes that fail pre-merge checks or are rolled back during a staged deployment are returned to the agent for revision. Human intervention may become necessary if an agent repeatedly fails to satisfy the checks, if checks conflict, or if resolving the failure requires additional domain knowledge.

\subsection{Example: A refund service}

Consider a service that issues refunds. Assume that its specification includes four properties that have been reviewed and approved by a domain expert: (1)~cumulative refunds never exceed the original charge, (2)~unauthorized refund requests never lead to a payment, (3)~every eligible and authorized refund request eventually leads to the requested refund, and (4)~a repeated refund request does not lead to a second payment. The protected artifacts in this example include the specification of these properties, the authorization policy, and the property-based tests and their generators. Assuming that completed refunds cannot be reversed, the acceptance criteria for changes affecting refund processing must be satisfied before deployment.

Consider three change requests for this service: (a)~replace the library used to compute refund totals, (b)~allow refunds exceeding the purchase price in exceptional cases, and (c)~improve the performance of refund processing. For request~(a), assume that library replacement is an authorized class of change, restricted to modifications of dependency files and the module using the library. The resulting change can be merged without manual review if it satisfies these restrictions and the property-based tests pass on generated sequences of charges and refunds. For simplicity, this example considers only four properties, which do not constitute a complete specification of the service. Authorizing such a class in practice would require evidence that its verification suite adequately addresses the risks associated with replacing the library. Request~(b) would require a revision of property~(1), which would itself be subject to manual review before the corresponding implementation could be accepted. If the agent implementing request~(c) also disables the test for property~(4), the resulting change requires manual review because the test is a protected artifact, regardless of the wording of the request.

\section{Limitations}

Review by exception relies on developers establishing adequate acceptance criteria and retaining the expertise required to maintain them. Its adoption may also affect the benefits of code review beyond defect detection and the attribution of accountability.

\subsection{Verification and validation}

The verification suite provides evidence of conformance to the specification. Whereas tests and runtime monitors provide evidence based on observed executions, static analysis and formal proofs can, under certain assumptions, establish that a property holds for all executions. These mechanisms do not, on their own, establish whether the specification accurately captures users' requirements, which is the task of validation. This limitation is closely related to the test oracle problem (i.e., the difficulty of distinguishing desired from incorrect behavior for a given input), for which Barr et al.\ conclude that ``the final source of test oracle information remains the human'' when automated techniques are inadequate~\cite{barr2015}.
Automated program repair showed the limitations of tests as acceptance criteria before the advent of coding agents: generate-and-validate systems produce candidate patches and accept those that pass an existing test suite. Qi et al.\ analyzed the patches reported for three such systems, among them GenProg, and found that only 5 of the 110 GenProg patches that passed the test suite were correct~\cite{qi2015}.

Recent advances in the automated generation of formal proofs may make them more practical for verifying agent-written code, but they do not address the problem of validating the underlying specification. Generating an implementation, specifying its intended behavior, and proving that the implementation conforms to the specification are distinct capabilities. Ye et al.\ developed a benchmark of 189 programming tasks in the proof assistant Lean and separately evaluated the implementations, specifications, and proofs generated by the models~\cite{ye2025}.
The best model produced correct code for 72.6\% of the tasks, a sound and complete specification for 52.3\%, and a successful proof for 4.9\% in one trial. Even successful proofs of all specified properties do not establish the adequacy of a specification, since implementations that do not exhibit the intended behavior may satisfy an incomplete specification.

Before authorizing a class of change, developers therefore need to assess whether the specification and its associated verification mechanisms adequately address the risks associated with that class. The development of methods to support these assessments is an important research challenge for extending the range of changes that can be accepted automatically.

\subsection{The role of program comprehension}

Which aspects of a software system would developers still need to understand? Storey separates cognitive debt (the erosion of the shared understanding of how a system works) from intent debt (the absence of clear goals, constraints, and rationale concerning the purpose of the system)~\cite{storey2026}.
We expect cognitive debt at the implementation level to become increasingly difficult to avoid if software projects are to take advantage of the rate at which coding agents can generate and modify code. This makes addressing intent debt all the more important: if developers cannot maintain an understanding of every implementation, they need to understand what the system is intended to do. Review by exception provides an incentive to document that intent, since automated acceptance depends on explicitly stated properties of the software. Within authorized classes, developers do not need to inspect the implementation before a change is merged, although they may still do so for learning, debugging, and auditing. The resulting loss of familiarity with the implementation may complicate debugging and incident response, increasing reliance on agents to diagnose failures and on the verification suite to assess proposed fixes. Developers still need to understand the intended behavior of the system, its architecture, and the properties and assumptions underlying the verification suite. As in chip design, the primary focus of comprehension shifts from individual implementation details toward specifications, architecture, and verification.

Review by exception reduces reliance on human vigilance but does not resolve Bainbridge's second irony concerning the deterioration of skills. Engineers responsible for specifying properties and developing verification mechanisms need to understand how implementations fail, even as they may have fewer opportunities to develop implementations themselves. Improvements in code generation may thus make it increasingly difficult for developers to acquire the experience required to design effective verification mechanisms. Software projects will therefore need to give developers opportunities to acquire and maintain implementation-level expertise even when most implementation work is automated.

\subsection{Other benefits of code review}

An empirical study of code review at Microsoft documented several benefits beyond defect detection. Bacchelli and Bird observed and interviewed 17 developers, classified 570 review comments, and surveyed 165 managers and 873 programmers. Their findings indicate that defect detection was less prominent in code review than participants expected and identify knowledge transfer, shared awareness, and the identification of alternative solutions as additional benefits~\cite{bacchelli2013}.
Projects adopting review by exception may need alternative mechanisms to retain these benefits, such as collaborative reviews of protected artifacts and architectural decisions or summaries of changes to system behavior. Evaluations of review by exception will therefore also need to assess its effects on knowledge transfer, shared awareness, and the identification of alternative solutions.

\subsection{Accountability and AI governance}

Accepting agent-written code without per-change review raises the questions of who exercises oversight and who is accountable for accepted changes. We use the term \emph{human oversight} to refer to the ability of humans to assess and reject the outputs of an AI system. Per-change review is one mechanism for exercising human oversight of coding agents, with approval typically attributed to an identifiable reviewer. However, attributing responsibility to a reviewer who has had only a few minutes to assess several hundred lines of generated code may provide little meaningful oversight. Review by exception makes it possible to distinguish several responsibilities: specifying the intended behavior of the system, establishing verification criteria, authorizing classes of changes and accepting their residual risks, and maintaining the infrastructure that enforces these decisions. This separation of responsibilities has implications for AI governance, particularly for organizational policies that determine which tasks can be delegated to AI systems and who is accountable for their outcomes. Auditors can assess compliance by examining approvals of changes to protected artifacts, records of authorized classes, and the verification evidence associated with individual merges. Each automatically accepted change can thus be traced to the evidence supporting its acceptance and to the parties who authorized its class. In regulated environments, review by exception requires that applicable standards permit automated review. Some already do: the Payment Card Industry Data Security Standard requires that custom software is reviewed before release, allows this review to be manual or automated, and requires a reviewer other than the author only if the review is manual (Requirements 6.2.3 and 6.2.3.1)~\cite{pcidss2024}.
In Requirement 6.5.1, the same standard also requires a documented approval by authorized parties for changes to production systems (an approval that remains necessary when the code is not read by a person).

\section{Implications}

Practitioners could initially identify and restrict access to protected artifacts, e.g., by specifying the corresponding paths in a repository for tests, properties, build configurations, deployment monitors, and agent permissions. Projects could then identify a class of changes for which sufficiently thorough verification mechanisms already exist, such as certain dependency updates or updates to generated clients, and automate the acceptance of changes within that class. Relevant evaluation metrics include the proportion of changes accepted without manual review, the frequency of rollbacks and incidents associated with these changes, the proportion of incorrect changes identified through audits, and the human effort required for review. When defects escape the verification suite, developers need to investigate whether the checks were inadequate, the specification was incorrect, assumptions about the execution environment were violated, or the verification infrastructure failed.

We hypothesize that, within authorized classes of change, acceptance based on independently established verification criteria does not result in more incorrect changes being merged than manual per-change review while requiring less human effort. A comparative study could evaluate manual code review, AI-based code review, and review by exception on the same set of agent-written changes. Such a study could compare the number and severity of undetected defects, the proportion of correct changes that are rejected, the proportion of changes eligible for automatic acceptance, and the human effort required by each approach. Such an evaluation would require an independent oracle and classes authorized independently of the changes under evaluation, and it would need to account for the effort associated with developing and maintaining the verification suite.

Measuring the extent to which a specification and its associated verification suite capture the intended behavior of a system remains an open problem. While class membership can in some cases be determined based on the artifacts modified by a change, determining whether a change belongs to a class defined in terms of behavioral properties is more challenging. Further research is needed to operationalize the independence of agent-generated code and its verification mechanisms and to investigate how protected artifacts evolve as projects increasingly rely on coding agents.

Verifiability may become an increasingly important software quality attribute. Open questions include how existing software quality attributes, such as modularity and testability, relate to the verifiability of agent-written code, how verifiability can be measured, and which design practices support automated verification (e.g., explicit contracts, well-defined component boundaries, and limited side effects). In an AI-native world, developers might favor a design that supports the automated verification of subsequent changes over one that primarily supports their manual implementation. This also raises the question of how existing software systems can be refactored to increase the proportion of future changes that can be accepted based on automated verification.

Software engineering education will need to prepare students to specify properties, construct test oracles, evaluate the adequacy of verification suites, and establish criteria for the automated acceptance of agent-written changes. However, students still need experience in implementing software, as this experience may be important for developing an understanding of how implementations fail and how such failures can be detected.

\section{Conclusion}

The increasing use of coding agents calls into question the scalability and effectiveness of manual per-change code review. We have drawn on Bainbridge's work on the ironies of automation and the history of verification in chip design to propose review by exception, in which human review is required for changes to protected artifacts and for changes outside predefined, authorized classes. Rather than asking how developers can review increasing volumes of generated code, we argue for investigating how developers can establish and maintain the verification mechanisms necessary to accept such code without manual review. We expect specifying intended behavior and developing verification infrastructure to become primary responsibilities of software engineers. Future research will need to establish for which classes of change this approach can achieve comparable or better outcomes than conventional code review while requiring less human effort.

\section{Acknowledgments}
The author thanks the organizers and participants of the Thoughtworks Future of Software Development Retreat Europe (Switzerland, June 2026) and NII Shonan Meeting No.~255, ``The Future of Refactoring in the Era of Generative Artificial Intelligence'' (Japan, November 2026), for discussions that informed this paper.

The author used Claude and ChatGPT to brainstorm the argument and to draft and revise text throughout the manuscript. All content was reviewed and edited by the author, who retains full responsibility for the final work.

\bibliographystyle{IEEEtran}
\bibliography{references}

\begin{IEEEbiography}{Christoph Treude}{\,}is an Associate Professor of Computer Science in the School of Computing and Information Systems at Singapore Management University, Singapore. His research aims to improve the quality, reliability, and trustworthiness of software systems, with a current focus on human-AI collaboration in software development and the engineering of artifacts that steer AI coding agents. His work has received three ACM SIGSOFT Distinguished Paper Awards at ASE 2019, ICSE 2021, and MSR 2025. His research has been funded by Singapore's Ministry of Education, the Australian Research Council, the Japan Society for the Promotion of Science, and industry partners including Google, Meta, and IBM. He serves as Associate Editor-in-Chief of IEEE Transactions on Software Engineering and was recently Program Co-Chair of FSE 2026. Treude received a Ph.D. from the University of Victoria, Canada. He is a Member of IEEE. Contact him at ctreude@smu.edu.sg.
\end{IEEEbiography}

\end{document}